\documentclass[aps,prb,twocolumn]{revtex4-2}
\usepackage{amsmath}
\usepackage{amssymb}
\usepackage{amsfonts}
\usepackage{relsize}
\usepackage{esint}
\usepackage{bbold}
\usepackage{graphicx}
\usepackage{dcolumn}
\usepackage{bm}
\usepackage{epsfig}
\usepackage{float}
\usepackage[colorlinks=true, citecolor=red, urlcolor=blue, linkcolor=blue]{hyperref}

\usepackage{bookmark}

\usepackage{hyperref}
\usepackage{cleveref}

\renewcommand{\vec}[1]{\boldsymbol{#1}}

\begin{document}

\title{Partial time-reversal transformation and associated string order parameter
to diagnose symmetry-protected topological phases}

\author{Kai-Ming Zhang}
\affiliation{Center of Theoretical Physics, College of Physics, Sichuan University, Chengdu 610065, China}

\author{Li-Xiang Cen}
\email{lixiangcen@scu.edu.cn}
\affiliation{Center of Theoretical Physics, College of Physics, Sichuan University, Chengdu 610065, China}

\author{Jianwei Xu}
\affiliation{School of Mathematics and Statistics, Shaanxi Normal University, Xi'an, 710119, China}

\begin{abstract}
A general framework for partial time-reversal (TR) transformations is developed,
in which rigorous physical criteria are established to define and quantify
the partial TR operations. For canonical matrix product state (MPS) wave functions,
it is demonstrated that single-site complex conjugation satisfies only a subset
of these criteria, whereas applying partial TR to sufficiently large contiguous spin
blocks--or equivalently, coarse-grained effective sites--fulfills all
requirements.
Leveraging this construction, we propose two string
order parameters: a general one for non-canonical MPS that identifies mathematically
the $\mathbb{Z}_2$ topological charge of TR symmetry-protected topological (SPT)
phases, and a slightly modified version for canonical MPS corresponding to the
expectation value of a physically realizable unitary operation.
We further validate the framework by applying it to diagnose
TR-SPT phases in an MPS ansatz and a bilinear-biquadratic Heisenberg model.
\end{abstract}

\maketitle

\section{Introduction}\label{Section:Intro}

Time reversal (TR) symmetry is fundamental to many celebrated discoveries in condensed matter physics,
including the quantum spin Hall effect, topological insulators, and topological superconductors \cite{kane1,kane2,moore,kane3,kaneRMP,zhangRMP,wong2012}. In one dimension ($1$D), TR symmetry protected
topological (SPT) phases \cite{wen2009,pollmann2010,wen1,schuch2011,wen2,pollmann2012s,ogata2019}
exhibit an additional
$\mathbb{Z}_2$ classification
beyond the conventional Landau paradigm of symmetry breaking. The textbook example is the spin-$1$
Haldane chain \cite{haldane,AKLT}:
although the bulk is gapped and its ground state appears locally trivial, cutting the chain open
inevitably exposes a fractional spin-$\frac 12$ degree of freedom at each boundary. Such a fractional
spin signals that the TR symmetry is not merely passive here; rather, it protects a
subtle ``anomaly" \cite{anomaly1,anomaly2} that the bulk must sustain.
In two dimensions, TR symmetry further enriches phases with intrinsic topological
order \cite{chen2011,SET1,SET2,SET3,SET4,SET5,SET6}:
as an anti-unitary operation, it acts projectively on anyonic quasiparticles,
pairing self-conjugate anyons into Kramers doublets. The resulting
symmetry-fractionalization pattern, subject to self-consistency constraints,
leads to
distinct symmetry-enriched topological (SET)
phases within the same topological order.

Since SPT and SET phases exhibit no local symmetry breaking and admit no locally
detectable order parameter,
the string order parameter (SOP) \cite{den} and its extended variants
have been proposed as diagnostic probes.
The SOP was originally introduced to reveal the hidden order in the
Haldane phase of the Affleck-Kennedy-Lieb-Tasaki (AKLT) model on
the spin-$1$ Heisenberg antiferromagnetic chain \cite{AKLT,den},
and has since evolved into a systematic tool for probing topological invariants:
SOPs with distinct constructions
have been devised, enabling the identification of a wide range of SPT
and SET phases, including those hosting on-site unitary symmetries,
spatial reflection and TR symmetry \cite{cirac2012,pollmann2012,pollmann2013}.
This line of development also dovetails naturally
with the framework of
generalized and higher-form symmetries \cite{anomaly1,TFT2025}, in which nonlocal correlators
and their selection rules encode the global topological structure
of a phase.

In contrast to spatial reflection and on-site unitary symmetries,
whose partial operations can be naturally defined by acting on a portion
of the system, the anti-unitarity of TR introduces an inherent ambiguity
when one attempts to apply the complex conjugate to a subset of the wave function.
A modified way \cite{pollmann2012} has been proposed to construct the TR SOP,
which sidesteps the aforementioned difficulty via two wave function copies
and a swapping operation on adjacent spin-chain segments, enabling extraction
of the TR-SPT topological invariant.
However, despite its utility as a diagnostic tool,
this doubled-wave-function scheme does not qualify as a genuine partial
TR transformation acting on the quantum state.
In principle, a bona fide partial TR transformation must be tied to the
gauging of TR symmetry--localizing an anti-unitary operation is itself
a highly nontrivial task--and is expected to act exclusively on the targeted
subsystem, leaving the rest of the system intact.
Whether such a partial TR transformation can be
rigorously formulated, and whether it can further serve as a physically accessible
probe of TR-protected topology, are the central questions we will address.

In this work, we investigate the consistency of partial TR transformations on
$1$D TR-symmetric many-body states represented as matrix product states (MPSs),
and on this basis we construct SOPs that diagnose the
$\mathbb{Z}_2$ classification
of TR-SPT phases. We first distill three criteria to determine
the legitimate partial TR operation.
We show that the naive site-local complex conjugation violates these criteria,
whereas full compliance is achieved once the MPS is cast into its canonical
form and the partial TR is applied to a block of sufficiently many contiguous sites.
Furthermore, we devise SOPs by the overlap of the wave function
in which the partial action of the complex conjugate is replaced by the Hermitian
conjugate. For generic non-canonical MPSs, we show that the SOP provides
a rigorous mathematical framework for identifying the
topological class of TR-SPT phases. For canonical MPSs, we further demonstrate
that a slightly modified construction of the
SOP corresponds to the expectation value of a unitary operator acting
solely on the targeted subsystem, which can therefore be accessed physically.

The remainder of this paper is organized as follows. In Sec. II, we develop
the framework of the partial TR transformation: we enumerate the three
consistency criteria, examine the failure of the naive site-local
construction, and show how the canonical gauge fixing, supplemented by a
coarse-graining of contiguous sites, restores compliance with all of them.
In Sec. III, we turn to the diagnosis of TR-SPT phases: we prove that
the general SOP, constructed from the
Hermitian-conjugate-modified partial TR, rigorously determines the
topological class of non-canonical MPSs, and we modify the construction
slightly for canonical MPSs, which constitutes a physically realizable
measurement protocol. The devised SOP is then applied to characterize the topological property
of concrete physical models in Sec. IV, including an MPS ansatz and a
bilinear-biquadratic Heisenberg model with TR symmetry.
Finally, we present a summary and outlook in Sec. V.

\section{Partial TR transformation on matrix product states}

\subsection{TR symmetry and the criteria to define
a partial TR transformation}

Let us begin by considering the many-body wave function
of an infinite $1$D spin system, that is, the translationally invariant MPS
which takes the form
\begin{eqnarray}
  |\bar{\psi}\rangle &=&\mathcal{N}_0^{-1/2}|\psi\rangle  \nonumber  \\
  &=&\mathcal{N}_0^{-1/2}\sum_{\{i_k\}}{\rm Tr}(A^{i_1}\cdots A^{i_N})|i_1\cdots i_N\rangle,
\end{eqnarray}
where $A^i$ ($i=1,\cdots,d$) are $D\times D$ matrices and
the summation is taken over all spins $k=1,\cdots,N$.
The state $|\bar{\psi}\rangle$ and $|\psi\rangle$ denote the
normalized and unnormalized wave functions, respectively, and
$\mathcal{N}_0={\rm Tr}E_A^N$ is the normalized factor with the
transfer matrix defined by $E_A\equiv\sum_i (A^i)^*\otimes A^i$.
Suppose that the wave function is invariant under the TR transformation:
$\mathcal{T}=U_y^{\otimes N}\mathcal{K}$,
where $\mathcal{K}$ denotes the complex conjugate and
$U_y\equiv e^{i\pi S_y}$
represents a $\pi$ rotation about the $y$ axis.
Note that $U_y$ satisfies the relation $U_y=U_y^*=\pm U_y^\dagger$
and the signs ``$+$" and ``$-$"
are responsible for integer and half-integer spins, respectively.
Since one can always impose $\mathcal{T}|\psi\rangle =|\psi\rangle$
by redefining the global phase factor of $|\psi\rangle$, it implies
\begin{equation}
 \sum_{i^\prime}U_y^{ii^\prime}(A^{i^\prime})^*=X_AA^iX_A^{-1}\equiv\tilde{A}^i.
 \label{relation}
\end{equation}
Without loss of generality, one can set the modulus of $X_A$ to satisfy
$|\det X_A|=1$. Note that for the canonical MPS,
there is (see Appendix \ref{appda}): $X_A^{-1}=X_A^\dagger$, thus the transformed
$\{\tilde{A}^i\}$ will keep the canonical form.
Furthermore, for the system with integer spins, the topological class
of the TR-SPT wave function is classified
by the charge \cite{pollmann2010,wen1} $X_A^*X_A=\pm 1$, which follows from:
(1) $A^i=X^*_AX_AA^i(X^*_AX_A)^{-1}$ together with $|\det X_A|=1$
lead to $X^*_AX_A=e^{i\phi}I$,
(2) $(X_A^*)^*=(X_A^{\dagger}e^{i\phi})^*=X_Ae^{-i2\phi}$, hence
$e^{i\phi}=\pm1$.

We now consider TR transformations applied to an arbitrary subsystem
of the many-body wave function $|\psi\rangle$ or its corresponding density operator $\rho_{tot}\equiv|\psi\rangle\langle\psi|$.
The formulation of such a partial TR transformation is inherently tied to
the gauging of TR symmetry, a highly non-trivial task to
localize the action of TR due to its anti-unitary character.
For an ideal definition one should expect the following criteria:

\noindent (a) Consistency of reduced density operator outputs.
For a specified partial TR operation $\mathcal{T}_a$ acting exclusively
on subsystem $a$, the transformed state $\mathcal{T}_a|\psi\rangle$
must yield a physically consistent
reduced density operator for the target subsystem, satisfying the relation
\begin{equation}
{\rm Tr}_{\bar{a}}[(\mathcal{T}_a|\psi\rangle)(\mathcal{T}_a|\psi\rangle)^\dagger]
=\mathcal{T}\rho_a= U_y\rho_a^*U_y^\dagger,
\end{equation}
where $\rho_a={\rm Tr}_{\bar{a}}\rho_{tot}$ denotes the reduced density operator
describing the original state of subsystem $a$, and $\bar{a}$
represents the complement of subsystem $a$, that is, the partial
trace ${\rm Tr}_{\bar{a}}$ is performed over all degrees of freedom
associated with subsystems other than $a$.

\noindent (b) Invariance of untargeted subsystems. The partial TR operation
must leave the state of all complementary subsystems unchanged, i.e.,
\begin{equation}
{\rm Tr}_{a}[(\mathcal{T}_a|\psi\rangle)(\mathcal{T}_a|\psi\rangle)^\dagger]
=\rho_{\bar{a}}={\rm Tr}_{a}\rho_{tot}.
\end{equation}

\noindent (c) Factorizability condition. The joint TR
transformation $\mathcal{T}=\mathcal{T}_{abc\cdots}$ acting on the union
of subsystems satisfies the factorization property
\begin{equation}
\mathcal{T}_{abc\cdots}|\psi\rangle=\mathcal{T}_{a}\mathcal{T}_{b}\mathcal{T}_{c}\cdots|\psi\rangle.
\end{equation}

To satisfy criteria (a) and (b), a natural candidate for the construction
of the partial TR operation is to adopt the Schmidt decomposition form
$|\psi_{abc\cdots}\rangle=\sum_k\lambda_k|e_k^a\rangle|e_k^{\bar{a}}\rangle$,
then perform complex conjugation on the Schmidt basis, that is,
$\mathcal{K}_a|\psi_{a\bar{a}}\rangle=\sum_k\lambda_k(|e_k^a\rangle)^*|e_k^{\bar{a}}\rangle$.
Differing from on-site unitary symmetries, criteria (a) and (b) holding
here does not necessarily guarantee the criterion (c), that is,
$\mathcal{T}_{ab}|\psi_{abc\cdots}\rangle \neq \mathcal{T}_{a}\mathcal{T}_{b}|\psi_{abc\cdots}\rangle $
in general. This is due to the inconsistency arising from
applying the complex conjugation to the Schmidt bases of the composite subsystem $(ab)$
and to those of the local $a$ and $b$ separately.
Indeed, in contrast to criteria (a) and (b), which are inherently natural
and mandatory requirements, the criterion (c) is not necessary unless joint
partial TR transformations are involved:
its nontriviality is related to the possible gauging of TR symmetry.
In what follows, we will examine
the partial TR operation on
the MPS wave function and show how it is possible to
fulfill these outlined criteria.

\subsection{Partial TR transformation on the canonical MPS:
Compliance of the first criterion}

Let us consider the partial TR definition formulated for the MPS
in Refs. \cite{chenPRX,jones2026},
say, $\mathcal{T}_{s_1}=U_y\otimes I^{\otimes (N-1)}\mathcal{K}_{s_1}$
on the target subsystem $s_1$,
where the action of the partial complex conjugate $\mathcal{K}_{s_1}$
is defined as
\begin{equation}
\mathcal{K}_{s_1}|\psi\rangle =\sum_{\{i_k\}}{\rm Tr}
[(A^{i_1})^*A^{i_2}\cdots A^{i_N}]|i_1\cdots i_N\rangle.
\label{complex}
\end{equation}
It appears that this definition fails to satisfy the first two criteria
for the general non-canonical MPS representation.
However, by enforcing the representative matrices $\{A^{i}\}$
to be of canonical form,
the criterion (a) can be satisfied.
To demonstrate this result,
we first note that a canonical MPS admits two equivalent tensor parametrizations:
$\{A^i=\Gamma^i\Lambda\}$ and $\{\bar{A}^i=\Lambda\Gamma^i\}$
where $\Lambda ={\rm diag}\{\lambda_1,\cdots,\lambda_D\}$ is a $D\times D$
non-negative diagonal matrix with normalized singular values
$\sum_j\lambda_j^2=1$. These two tensor families
satisfy
\begin{equation}
\sum_i(\bar{A}^i)^\dagger\bar{A}^i=\sum_i A^i(A^i)^\dagger=I.
\label{canon0}
\end{equation}
Equivalently, one can introduce the transfer matrices
$E_{A}=E_\Gamma E_\Lambda$ and $E_{\bar{A}}=E_\Lambda E_\Gamma$,
where $E_\Gamma\equiv\sum_{i}(\Gamma^{i})^*\otimes\Gamma^{i}$
and $E_\Lambda\equiv\Lambda\otimes\Lambda$. Then the canonical
relation in Eq. (\ref{canon0})
can be encoded in the property that the
dominant right eigenvector $|\Phi_R\rangle$
of $E_{A}$ and the dominant left eigenvector $\langle\bar{\Phi}_L|$ of
$E_{\bar{A}}$ responsible for their largest eigenvalue $\eta_1=1$
take the form
\begin{equation}
|\Phi_R\rangle=|\bar{\Phi}_L\rangle=\sum_{j=1}^D|jj\rangle.
\label{canon}
\end{equation}
Notice further that $E_{A}$ and $E_{\bar{A}}$ are connected
via $E_{A}E_\Gamma=E_\Gamma E_{\bar{A}}$ and $E_{\bar{A}}E_\Lambda=E_\Lambda E_{A}$.
It means that $E_\Lambda|\Phi_R\rangle=\sum_i\lambda_j^2|jj\rangle$ constitutes
the right eigenvector of $E_{\bar{A}}$:
$E_{\bar{A}}(E_\Lambda|\Phi_R\rangle )=E_\Lambda|\Phi_R\rangle$.
Similarly, $\langle\bar{\Phi}_L|\Lambda$ constitutes the left eigenvector
of $E_{A}$. Therefore, the adjoint eigenvectors of $|\Phi_R\rangle$ and
$|\bar{\Phi}_L\rangle$ are given by
\begin{equation}
|\Phi_L\rangle=|\bar{\Phi}_R\rangle=\sum_{j=1}^D\lambda_j^2|jj\rangle,
\label{tune1}
\end{equation}
and they satisfy
$\langle\Phi_L|\Phi_R\rangle=\langle\bar{\Phi}_L|\bar{\Phi}_R\rangle =1$.

The action of the complex conjugate $\mathcal{K}_{s_1}$
on the canonical MPS wave function yields
\begin{eqnarray}
  |\psi\rangle &=&\sum_{jk}\lambda_j\lambda_k
  |\phi_{jk}\rangle|e_{kj}^{(N-1)}\rangle  \nonumber  \\
  \rightarrow &&\sum_{jk}\lambda_j\lambda_k
  (|\phi_{jk}\rangle)^*|e_{kj}^{(N-1)}\rangle
  \label{wavefunction}
\end{eqnarray}
where the states $|\phi_{jk}\rangle\equiv\sum_{i_1}\Gamma^{i_1}_{jk}|i_1\rangle$
are generally not orthogonal across different index pairs, while the basis
states $\{|e_{kj}^{(N-1)}\rangle\}$, specified by the form
\begin{eqnarray}
  |e_{kj}^{(l)}\rangle &=&\sum_{i_1\cdots i_l}
  (\Gamma^{i_1}\Lambda\cdots \Gamma^{i_{l-1}}
  \Lambda\Gamma^{i_l})_{kj}|i_1\cdots i_l\rangle   \nonumber  \\
  &\equiv&\sum_{i_1\cdots i_l}
  \tilde{\Gamma}^{i_1\cdots i_l}_{kj}|i_1\cdots i_l\rangle ,
  \label{basis}
\end{eqnarray}
turn out to form an orthogonal set in the limit $l\rightarrow \infty$.
This can be seen since the corresponding inner product
\begin{eqnarray}
\langle e_{jk}^{(l)}|e_{j^\prime k^\prime}^{(l)}\rangle&=&
\langle jj^\prime|\sum_{i_1\cdots i_l}(\tilde{\Gamma}^{i_1\cdots i_l})^*\otimes
\tilde{\Gamma}^{i_1\cdots i_l}|kk^\prime\rangle \nonumber \\
&=&\langle jj^\prime|E_{A}^{l-1}E_\Gamma|kk^\prime\rangle  \nonumber \\
&=&\langle jj^\prime|E_\Gamma E_{\bar{A}}^{l-1}|kk^\prime\rangle .
\end{eqnarray}
In the thermodynamic limit $l\rightarrow \infty$,
$E_{A}^{l-1}$ and $E_{\bar{A}}^{l-1}$ asymptotically reduce to projective
operators: $E_{A}^{l-1}=|\Phi_R\rangle\langle\Phi_L|$ and
$E_{\bar{A}}^{l-1}=|\bar{\Phi}_R\rangle\langle\bar{\Phi}_L|$.
Note further the fact $E_\Gamma |\bar{\Phi}_R\rangle =|\Phi_R\rangle$
and $\langle\Phi_L|E_\Gamma =\langle\bar{\Phi}_L|$, one obtains
\begin{equation}
\lim_{l\rightarrow \infty}\sum_{i_1\cdots i_l}(\tilde{\Gamma}^{i_1\cdots i_l})^*
\otimes \tilde{\Gamma}^{i_1\cdots i_l}
=|\Phi_R\rangle\langle\bar{\Phi}_L|.
\label{longgamma}
\end{equation}
Therefore,
\begin{equation}
\langle e_{jk}^{(N-1)}|e_{j^\prime
k^\prime}^{(N-1)}\rangle=\delta_{jj^\prime}\delta_{kk^\prime},
\end{equation}
i.e., they are orthonormal if the state $|\psi\rangle$ is normalized.
This leads to the closed-form expression for the partial
TR transformed density matrix
\begin{eqnarray}
\mathcal{T}\rho_{s_1}&=&U_y\sum_{jk}
\lambda_j\lambda_k|\phi_{jk}^*\rangle\langle\phi_{jk}^*|U_y^\dagger  \nonumber \\
&=&{\rm Tr}_{s_2\cdots s_N}[(\mathcal{T}_{s_1}|\psi\rangle)
(\mathcal{T}_{s_1}|\psi\rangle)^\dagger].
\end{eqnarray}

\subsection{Violation of the second criterion and the way out by coarse-graining sites}

While the canonical MPS gauge fixing procedure successfully restores
compliance with the criterion (a), this construction still
fails to satisfy the criterion (b): the partial TR will affect the density operator of
other subsystems.
This violation can be verified by evaluating the reduced density operator
of a representative non-target lattice site, for example site $s_2$.
Analogous to the form in Eq. (6), we recast the wave
function $|\psi\rangle$ as:
\begin{equation}
  |\psi\rangle =\sum_{jk}\lambda_j\lambda_k
  (\sum_{i_2}\Gamma^{i_2}_{jk}|i_2\rangle)|f_{kj}^{(N-1)}\rangle,
  \label{wavefunction2}
\end{equation}
where $\{|f_{jk}^{(N-1)}\rangle\}$ denotes the orthogonal basis set
associated with the partition that isolates site $s_2$, which
follows a formally identical construction to
$\{|e_{jk}^{(N-1)}\rangle\}$, but spanning the
combined Hilbert space of sites $s_1,s_3,\cdots,s_N$. So the
reduced density operator of site
$s_2$ extracted from the wave function reads
\begin{eqnarray}
\rho_{s_2}&=&{\rm Tr}_{s_3\cdots s_Ns_1}(|\psi\rangle\langle\psi|)  \nonumber \\
&=&\sum_{jk}
\lambda_j\lambda_k(\sum_{i}\Gamma^{i}_{jk}|i\rangle)
(\sum_{i^\prime}\Gamma^{i^\prime}_{jk}|i^\prime\rangle)^\dagger.
\end{eqnarray}
On the other hand,
applying the partial complex conjugation
$\mathcal{K}_{s_1}$ on site $s_1$ transforms the full wave function
of Eq. (\ref{wavefunction2}) to:
\begin{equation}
  \mathcal{K}_{s_1}|\psi\rangle =\sum_{jk}\lambda_j\lambda_k
  (\sum_{i_2}\Gamma^{i_2}_{jk}|i_2\rangle)|\tilde{f}_{kj}^{(N-1)}\rangle.
  \label{wavefunction3}
\end{equation}
Here the basis states $\{|\tilde{f}_{jk}^{(N-1)}\rangle\}$ differ from
the set $\{|f_{jk}^{(N-1)}\rangle\}$ by replacing the site-$s_1$
tensor $\Gamma^{i_1}$ with
$(\Gamma^{i_1})^*$. This modification breaks the orthogonality
condition that the original $\{|f_{jk}^{(N-1)}\rangle\}$ basis satisfies
by construction.
As a direct consequence, the reduced density operator of site
$s_2$ extracted from the transformed state $\mathcal{K}_{s_1}|\psi\rangle$
(hence from the state $\mathcal{T}_{s_1}|\psi\rangle$) no longer matches
the original $\rho_{s_2}$ from the unperturbed
initial wave function:
${\rm Tr}_{s_3\cdots s_Ns_1}
[(\mathcal{K}_{s_1}|\psi\rangle((\mathcal{K}_{s_1}|\psi\rangle)^\dagger]\neq\rho_{s_2}$.

The failure of the single-site construction to
satisfy criterion (b) does not imply a general impossibility of
defining a consistent partial TR transformation.
The insight from the above analysis indeed illuminates that
this criterion (b) can be satisfied if the partial TR is performed
on a target subsystem of $l$ contiguous spins with sufficient large $l$.
That is, by defining the partial TR $\mathcal{T}^{(l)}=U_y^{\otimes l}\mathcal{K}^{(l)}$
on the canonical MPS where the subsystem-local complex conjugation acts as
\begin{equation}
\mathcal{K}^{(l)}|\psi\rangle =
\sum_{\{i_k\}}{\rm Tr}[(A^{i_1}\cdots A^{i_l})^*\cdots A^{i_N}]|i_1\cdots i_N\rangle.
\label{complex1}
\end{equation}
Since the wave function $|\psi\rangle$
can be recast as the form of Schmidt decomposition
\begin{equation}
  |\psi\rangle =\sum_{jk}\lambda_j\lambda_k|e_{jk}^{(l)}\rangle
  |e_{kj}^{(N-l)}\rangle,
  \label{wfdecom}
\end{equation}
the action of $\mathcal{T}^{(l)}$ is equivalent to imposing
a unitary transformation
$U_{\rm TR}=\sum_{ij}|\bar{e}_{jk}^{(l)}\rangle\langle e_{jk}^{(l)}|$
on the $l$-site subsystem where $\{|e_{jk}^{(l)}\rangle\}$ and
$\{|\bar{e}_{jk}^{(l)}\rangle\equiv U_y^{\otimes l}(|e_{jk}^{(l)}\rangle)^*\}$
are two orthonormal bases responsible for the eigenvectors of the initial
$\rho^{(l)}$ and the outcome $\mathcal{T}\rho^{(l)}$, respectively.
Hence both the aforementioned criteria (a) and (b) for
the partial TR transformation can be met.
Moreover, the factorizability condition can be recovered if one
coarse-grains consistently the spin sites into contiguous cells: $s_I,s_{II},\cdots$,
each of which is treated as an effective site. The wave function reads
\begin{equation}
|\psi\rangle =\sum_{jklm\cdots}\lambda_j|e_{jk}^{I}\rangle
  \lambda_k|e_{kl}^{II}\rangle\lambda_{l}|e_{lm}^{III}\rangle\cdots,
  \label{wfdecom1}
\end{equation}
which indicates a multi-partite Schmidt decomposition with
$|e_{jk}^{I,II,\cdots}\rangle$'s denoting the orthogonal
basis of the effective sites $s_I,s_{II},\cdots$.
Defining the partial TR operation on each coarse-grained
cell by conjugating only its effective tensor and applying
the corresponding local $U_y$ rotation, the resulting transformations
act independently on distinct factors of Schmidt bases. They therefore
commute and satisfy
$\mathcal{T}_{s_Is_{II}\cdots}=\mathcal{T}_{s_I}\mathcal{T}_{s_{II}}\cdots$.

\section{String order parameter for distinguishing TR-SPT phases}

We now turn to the detection of the topological charge associated with
TR symmetry for SPT phases. The topological property classified by the phase
factor $X_A^*X_A=\pm 1$ is gauge invariant:  its value is independent of
whether the MPS is expressed in canonical or non-canonical form.
The invariance can be verified as follows.
Let $\{A^i\}$ and $\{B^i\}$ be two sets of MPS matrices
related by a similar transformation $B^i=YA^iY^{-1}$ (setting $|\det Y|=1$).
For the state with TR symmetry, combining Eq. (\ref{relation}) and
the identity for $B^i$: $\sum_{i^\prime}U_y^{ii^\prime}(B^{i^\prime})^*=X_BB^iX_B^{-1}$,
we derive $X_B=e^{i\varphi}Y^*X_AY^{-1}$, from which the gauge invariance
follows immediately: $X_B^*X_B=X_A^*X_A$.
In what follows, we treat non-canonical and canonical MPSs
separately, and construct the corresponding general and special SOPs,
which reliably capture the intrinsic topological property of
TR-SPT phases. For non-canonical MPSs, we prove that the general string
order parameter provides a rigorous mathematical framework for identifying
their topological class. For the canonical MPS, we further
demonstrate that the special SOP not only
acts as a direct diagnostic for topological charge, but also
can be accessed through physically realizable operations.

\subsection{Mathematical determination of topological class for TR-SPT states}

Consider a given TR-symmetric MPS characterized by matrices
$\{A^i\}$, which in general is of non-canonical form. For bond dimension
$D=2$, the similarity transformation $X_A$ satisfying
Eq. (\ref{relation}) can be obtained via an analytical method analogous to that
developed for parity symmetry in Ref. \cite{cen}. For $D>2$, however, explicitly
constructing $X_A$ becomes mathematically nontrivial.
To circumvent this difficulty and determine directly the sign of the topological charge,
$X_A^*X_A=\pm 1$, we introduce a modified construction
of the partial TR transformation
$\tilde{\mathcal{T}}^{(l)}=U_y^{\otimes l}\tilde{\mathcal{K}}^{(l)}$
where the action of $\tilde{\mathcal{K}}^{(l)}$ is defined as
\begin{equation}
   \tilde{\mathcal{K}}^{(l)}|\psi\rangle
   =\sum_{\{i_k\}}{\rm Tr}[
   (A^{i_{1}}\cdots A^{i_{l}})^\dagger\cdots]|i_1\cdots i_N\rangle .
\label{TRdef}
\end{equation}
The modified operator $\tilde{\mathcal{K}}^{(l)}$ differs from the
standard $\mathcal{K}^{(l)}$
by replacing the complex conjugate ($*$) with Hermitian conjugate
($\dagger$).
As we prove below,
this construction yields a simple string-type quantity that unambiguously
extracts the topological information of TR-SPT phases. Explicitly,
we define the SOP as
\begin{equation}
	{\rm SO}\equiv\lim_{l\rightarrow \infty}
\langle\bar{\psi}|\tilde{\mathcal{T}}^{(l)}|\bar{\psi}\rangle
=\lim_{l\rightarrow \infty} \eta_1^{-l}\langle\Psi_L|(E_{t}^{l})^{T_2}|\Psi_R\rangle,
\label{stringT}
\end{equation}
where $|\Psi_{L,R}\rangle\equiv |\Psi_{L,R}^1\rangle$ denote the left and
right eigenvectors of $E_A$ related to its
maximal eigenvalue $\eta_1$, respectively.
The modified transfer matrix $E_t$ reads
\begin{eqnarray}
E_t&\equiv&\sum_i (A^i)^*\otimes \sum_{i^\prime}U_y^{ii^\prime}(A^{i^\prime})^*  \nonumber \\
&=&\sum_i (A^i)^*\otimes X_AA^iX_A^{-1} .
\label{transfert}
\end{eqnarray}
Since $E_t$ possesses the same spectrum structure with that of $E_A$,
there is
\begin{equation}
{\rm SO}=\langle\Psi_L|(|\Psi^t_R\rangle\langle\Psi_L^t|)^{T_2}|\Psi_R\rangle,
\label{sop}
\end{equation}
where $|\Psi^t_{L,R}\rangle$ represent the corresponding left and right eigenvectors of $E_t$
responsible for the eigenvalue $\eta_1$. Therefore the SOP in Eq. (\ref{sop})
can be evaluated directly by virtue of the expression of $E_t$
[the first line of Eq. (\ref{transfert})], requiring no prior knowledge of
$X_A$.

\begin{figure}[t]
	\begin{center}
		\includegraphics[width=3.3 in,angle=0]{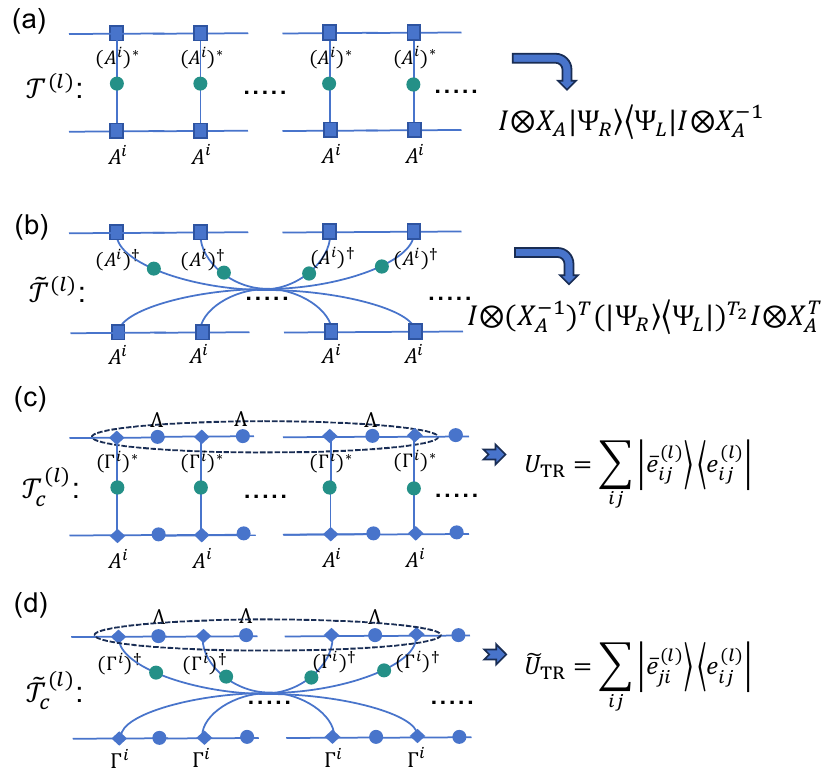}
	\end{center}
	\caption{Diagrammatic derivation of the string
order parameters ${\rm SO}$ and ${\rm SO}_c$ for the wave function which
is symmetric under the TR transformation: (a) Overlap of a general non-canonical
MPS $|\bar{\psi}\rangle$ with
$\mathcal{T}^{(l)}|\bar{\psi}\rangle =U_y^{\otimes l}\mathcal{K}^{(l)}|\bar{\psi\rangle}$,
which carries no information
about $X_A^*X_A$; (b) The string order ${\rm SO}$ where the complex conjugate
$\mathcal{K}^{(l)}$ is replaced by the Hermitian conjugate $\tilde{\mathcal{K}}^{(l)}$.
(c) Partial TR transformation on the canonical MPS; the overlap indicates
the expectation value of the unitary operator $U_{\rm TR}$. (d) The quantity ${\rm SO}_c$
in which $\tilde{U}_{\rm TR}$ corresponds to a modified TR transformation by replacing ($*$)
with $(\dagger)$.
}
	\label{fig1}
\end{figure}

On the other hand, the second line of Eq. (\ref{transfert}), as demonstrated formally below,
allows us to
prove rigorously that SO is a topological invariant that uniquely distinguishes TR-SPT phases.
Since $|\Psi^t_R\rangle\langle\Psi_L^t|$ is related
to $|\Psi_R\rangle\langle\Psi_L|$ by the same similarity relation shown in Eq (\ref{transfert}),
we obtain
\begin{equation}
	{\rm SO}=\langle\Psi_L|I\otimes (X_A^{-1})^T
	(|\Psi_R\rangle\langle\Psi_L|)^{T_2}I\otimes X_A^T|\Psi_R\rangle .
	\label{stringT1}
\end{equation}
It is instructive to note what would happen if the complex conjugate, rather than
the Hermitian conjugate, were used in the partial TR transformation of Eq. (\ref{TRdef}).
In that case, the term
$(|\Psi_R\rangle\langle\Psi_L|)^{T_2}$ contained in the above
expression will be replaced by the bare projector
$|\Psi_R\rangle\langle\Psi_L|$ [see Fig. \ref{fig1} (a) and (b)],
and the whole expression would reduce to a trivial product of the expectation values of
$X_A^*$ and $X_A$. Such an expression carries no information whatsoever about
the topological invariant $X_A^*X_A$. The Hermitian conjugate in $\tilde{\mathcal{T}}^{(l)}$
is thus essential for capturing the topological information.

To show explicitly the sign of ${\rm SO}$ distinguishes the SPT phases with $X_A^*X_A=\pm 1$,
let us further introduce the matrices $\xi$ and $\zeta$
\begin{equation}
	\xi_{ij}=\langle ij|\Psi_R\rangle, ~~\zeta_{ij}=\langle ij|\Psi_L\rangle,
\label{xizeta}
\end{equation}
i.e., we regard the two-index vectors $|\Psi_{R,L}\rangle$ as $D\times D$ matrices
$\xi$ and $\zeta$, respectively.
Following the fact that the transfer matrix $E_A$
obeys $E_A^*=X_A^*\otimes X_AE_A(X_A^*\otimes X_A)^{-1}$, one immediately obtains
\begin{equation}
	|\Psi_{R}^*\rangle \langle\Psi_{L}^*|
=X_A^*\otimes X_A|\Psi_{R}\rangle\langle\Psi_{L}|(X_A^*\otimes X_A)^{-1}.
\label{xezeta1}
\end{equation}
Combining it with Eq. (\ref{xizeta}), it is easy to verify that
\begin{equation}
	\xi^\dagger\zeta=X_A\xi^T\zeta^*X_A^{-1}.
	\label{rela}
\end{equation}
With these notations, we obtain (see Appendix \ref{appdb})
\begin{equation}
	{\rm SO}
	=\pm{\rm Tr}[(X_AX_A^\dagger)(\xi^\dagger\zeta)^\dagger(\xi^\dagger\zeta)],
	\label{result}
\end{equation}
in which $\pm$ accounts for the sign of the topological charge.
Since both $X_AX_A^\dagger$ and $(\xi^\dagger\zeta)(\xi^\dagger\zeta)^\dagger$
are positive,
it can be read off directly from that of ${\rm SO}$.

When the MPS is in the canonical form, the state
$|\Psi_{L,R}\rangle$ degenerates
to $|\Phi_{L,R}\rangle$ as shown in Eqs. (\ref{canon}) and (\ref{tune1}),
which leads to $\xi^\dagger\zeta=\Lambda^2$. Further note the
aforementioned fact $X_A^{-1}=X_A^\dagger$, so we can derive that
\begin{equation}
	{\rm SO}
	=\pm{\rm Tr}(\Lambda^4),
	\label{result1}
\end{equation}
which satisfies $|{\rm SO}|<1$. However, it is worth noting that
for general non-canonical MPS, the SOP defined above
cannot guarantee this ``natural" constraint $|{\rm SO}<1|$ autonomously
[see a special example shown in Eqs. (\ref{example1})-(\ref{strexamp})].
This peculiarity further confirms the conclusion that for non-canonical MPS,
neither $\mathcal{T}^{(l)}$ nor $\tilde{\mathcal{T}}^{(l)}$
is a physical operation corresponding to the partial TR transformation;
in particular, neither of these two operations can be realized by any
unitary or anti-unitary operation acting on the
$l$-site subsystem.

\subsection{Physical determination of the topological charge for the canonical MPS}

For a canonical MPS, the topological charge
associated with the TR symmetry can be extracted from a slightly different
SOP--one that, unlike the formal construction in Sec. III A,
corresponds to a physically realizable operation. Let the state possess the
canonical MPS form $\{A^i=\Gamma^i\Lambda\}$. We introduce the partial TR transformation
\begin{equation}
   \mathcal{T}_c^{(l)}|\psi\rangle=U_y^{\otimes l}\sum_{\{i_k\}}{\rm Tr}
   [(\Gamma^{i_{1}}\Lambda\cdots \Gamma^{i_{l}})^*\cdots]|i_1\cdots i_N\rangle,
\label{TRdef1}
\end{equation}
together with its modified construction
\begin{equation}
   \tilde{\mathcal{T}}^{(l)}_c|\psi\rangle=U_y^{\otimes l}\sum_{\{i_k\}}{\rm Tr}
   [(\Gamma^{i_{1}}\Lambda\cdots \Gamma^{i_{l}})^\dagger\cdots]|i_1\cdots i_N\rangle.
\label{TRdef2}
\end{equation}
We note that the definition of $\mathcal{T}_c^{(l)}$ here coincides with $\mathcal{T}^{(l)}$ in
Eq. (\ref{complex1}), since $\Lambda$ is real. The definition of
$\tilde{\mathcal{T}}_c^{(l)}$, however, differs from its counterpart $\tilde{\mathcal{T}}^{(l)}$
specified by Eq. (\ref{TRdef}): in the canonical form, the Hermitian conjugation
does not act on the matrix $\Lambda$ associated with the $l$-th site.
One can show explicitly that
\begin{equation}
   \tilde{\mathcal{T}}_c^{(l)}|\psi\rangle=
   U_y^{\otimes l}\sum_{ij}\lambda_i\lambda_j (|e_{ji}^{(l)}\rangle)^* |e_{ji}^{(N-l)}\rangle.
\label{TRdef3}
\end{equation}
In the limit $l\rightarrow \infty$, the action of
$\tilde{\mathcal{T}}_c^{(l)}$ on the $l$ contiguous sites
transforms the Schmidt basis of the subsystem into
\begin{equation}
   |e^{(l)}_{ij}\rangle\xrightarrow{\tilde{\mathcal{T}}_c^{(l)}}
   |\bar{e}^{(l)}_{ji}\rangle=U_y^{\otimes l}(|e^{(l)}_{ij}\rangle)^*.
\end{equation}
Since the orthonormality of the Schmidt basis is preserved under
this transformation, the action of $\tilde{\mathcal{T}}_c^{(l)}$ is
equivalent to a unitary operation
$\tilde{U}_{\rm TR}=\sum_{ij}|\bar{e}^{(l)}_{ji}\rangle\langle e^{(l)}_{ij}|$
acting on the $l$-site subsystem.

One can then introduce the corresponding SOP for the canonical MPS:
\begin{equation}
{\rm SO}_c\equiv\lim_{l\rightarrow \infty}\langle\psi|\tilde{\mathcal{T}}_c^{(l)}|\psi\rangle.
\end{equation}
It is crucial to note that, for a TR-symmetric canonical MPS, the
similarity (unitary) transformation satisfies $X_A=X_{\bar{A}}\equiv X$,
and it commutes with $\Lambda$ \cite{pollmann2010} (see Appendix \ref{appda}),
so that $\sum_{i^\prime}U_y^{ii^\prime}(\Gamma^{i^\prime})^*=X\Gamma^iX^\dagger$.
With these properties, the value of ${\rm SO}_c$
can be evaluated in a straightforward manner:
\begin{eqnarray}
{\rm SO}_c&=&
\lim_{l\rightarrow\infty}\sum_{ij}\lambda_i^2\lambda_j^2
\langle e_{ij}^{(l)}|U_y^{\otimes l}(|e_{ji}^{(l)}\rangle)^* \nonumber \\
&=&\lim_{l\rightarrow\infty}\sum_{ij}\lambda_i^2\lambda_j^2(\tilde{\Gamma}^{s_1\cdots s_l}_{ij})^*(X\tilde{\Gamma}^{s_1\cdots s_l}X^{\dagger})_{ji} \nonumber \\
&=&\sum_{ij}\lambda_i^2\lambda_j^2\langle ij|
I\otimes X|\Phi_R\rangle\langle\bar{\Phi}_L|I\otimes X^{\dagger}|ji\rangle  \nonumber  \\
&=&\sum_{ij}\lambda_i^2\lambda_j^2X_{ji}X^*_{ij},
\end{eqnarray}
where the second equality follows from the Schmidt-basis representation of Eq. (\ref{basis})
and the property of $\Gamma^i$ above, and the third equality
follows from Eq. (\ref{longgamma}). Making further use of the commutation relation
$[X,\Lambda]=0$, one obtains
\begin{equation}
{\rm SO}_c={\rm tr}(X\Lambda^2 X^*\Lambda^2)=\pm{\rm tr\Lambda^4}.
\end{equation}
In contrast to the formal construction for non-canonical MPS in Sec. III A,
${\rm SO}_c$ is given by the expectation value of a unitary operator
acting solely on the $l$-site subsystem; it thus constitutes a physically
realizable protocol and can be accessed through actual measurements.
To accomplish the transformation $\tilde{\mathcal{T}}_c^{(l)}$ (i.e., the unitary
operation $\tilde{U}_{\rm TR}$)
on the $l$-site subsystem in practice, one first performs the TR transformation
$\mathcal{T}$ on the $l$-site subsystem
$\rho^{(l)}=\sum_{ij}\lambda_i\lambda_j|e_{ij}^{(l)}\rangle\langle e_{ij}^{(l)}|$:
\begin{eqnarray}
\mathcal{T}\rho^{(l)}&=&\sum_{ij}\lambda_i\lambda_jU_y^{\otimes l}(|e_{ij}^{(l)}\rangle\langle e_{ij}^{(l)}|)^*(U_y^{\dagger})^{\otimes l} \nonumber \\
&=&\sum_{ij}\lambda_i\lambda_j|\bar{e}_{ij}^{(l)}\rangle\langle \bar{e}_{ij}^{(l)}|.
\end{eqnarray}
The one perform the swapping operation, i.e., rearranging the
basis as $|\bar{e}_{ij}^{(l)}\rangle\rightarrow |\bar{e}_{ji}^{(l)}\rangle$.
The Schmidt basis states $|e^{(l)}_{ij}\rangle$
can be obtained directly from the canonical MPS representation; alternatively,
if the complete MPS is not known a priori, one can perform quantum state
tomography on the reduced density matrix
$\rho^{(l)}$ of the $l$-site subsystem, from which the Schmidt basis
required for constructing $\tilde{U}_{\rm TR}$ can be extracted.

\section{TR string order parameters in specific Physical models}

\subsection{The MPS ansatz with TR symmetry}

To verify the validity of the previously proposed TR SOP
for characterizing topological charges, we consider an MPS defined by the
following tensors:
\begin{equation}
A_1=\left(
            \begin{array}{cc}
              \sqrt{\frac 23} & 0 \\
              0 & 0 \\
            \end{array}
          \right),
A_2=\frac {1}{\sqrt{3}}\left(
            \begin{array}{cc}
              0 & 1 \\
              g & 0 \\
            \end{array}
          \right),
A_3=\left(
            \begin{array}{cc}
              0 & 0 \\
              0 & \sqrt{\frac 23} \\
            \end{array}
          \right),
          \label{example1}
\end{equation}
in which the parameter $g$ is assumed to be real and positive.
This MPS is generally in a non-canonical form, and it reduces to the canonical MPS form
$A^i=\Gamma^i\Lambda$ only at the special point $g=1$, with $\Lambda =\frac {\sqrt{2}}{2}I_2$.
It is straightforward to verify that this state possesses TR
symmetry, with the corresponding transformed tensors given by
\begin{equation}
\tilde{A}_1=\left(
            \begin{array}{cc}
              0 & 0 \\
              0 & \sqrt{\frac 23} \\
            \end{array}
          \right),
\tilde{A}_2=\frac {-1}{\sqrt{3}}\left(
            \begin{array}{cc}
              0 & 1 \\
              g & 0 \\
            \end{array}
          \right),
\tilde{A}_3=\left(
            \begin{array}{cc}
              \sqrt{\frac 23} & 0 \\
              0 & 0 \\
            \end{array}
          \right)
          \label{example11}
\end{equation}
These transformed tensors are related to the original
$A^i$ via the similar transformation
$X_A=(\tiny{
\begin{array}{cc} 0 & -1/\sqrt{g} \\
                 \sqrt{g} & 0 \\
\end{array}})$.
The largest eigenvalue of $E_A$ is $\eta_1=\frac 13(2+g)$,
with the corresponding eigenvectors $|\Psi_R\rangle =g^{-1}|00\rangle+|11\rangle$,
$|\Psi_L\rangle =\frac 12(g|00\rangle+|11\rangle)$.
According to Eq. (\ref{result}), a negative topological charge can be determined
through the SOP:
\begin{equation}
{\rm SO}=-\frac 14(g+\frac 1g),
\label{strexamp}
\end{equation}
which reduces to ${\rm SO}={\rm SO}_c=-\frac 12$
at the canonical MPS point $g=1$. Meanwhile,
one can discern that as $g>2+\sqrt{3}$,
there is $|{\rm SO}|>1$, which indeed indicates that $\mathcal{T}^{(l)}$ and
$\tilde{\mathcal{T}}^{(l)}$ do not constitute real physical operations
for the general non-canonical MPS.

\subsection{TR string order parameterin a bilinear-biquadratic Heisenberg chain}

As a second illustrative example, we investigate the antiferromagnetic
bilinear-biquadratic spin-$1$ chain \cite{BLBQ1,BLBQ2}, whose Hamiltonian is defined as:
\begin{equation}
H(\varphi)=\cos\varphi\sum_i\vec{S}_i\cdot\vec{S}_{i+1}+
\sin\varphi\sum_i(\vec{S}_i\cdot\vec{S}_{i+1})^2.
\label{bili}
\end{equation}
This is a paradigmatic model for exploring topological phases:
a series of distinct quantum phase transitions emerges in this
system when the relative strength between the bilinear exchange
interaction and the biquadratic exchange interaction is tuned.
In the pure bilinear antiferromagnetic limit,
$H(\varphi)$ reduces to the well-known antiferromagnetic Heisenberg
model; the gapped Haldane phase remains stable
until the Uimin-Lai-Sutherland point at
$\varphi=\pi/4$, where the bilinear and biquadratic coupling
strengths become equal.

\begin{figure}[t]
	\begin{center}
		\includegraphics[width=3.3 in,angle=0]{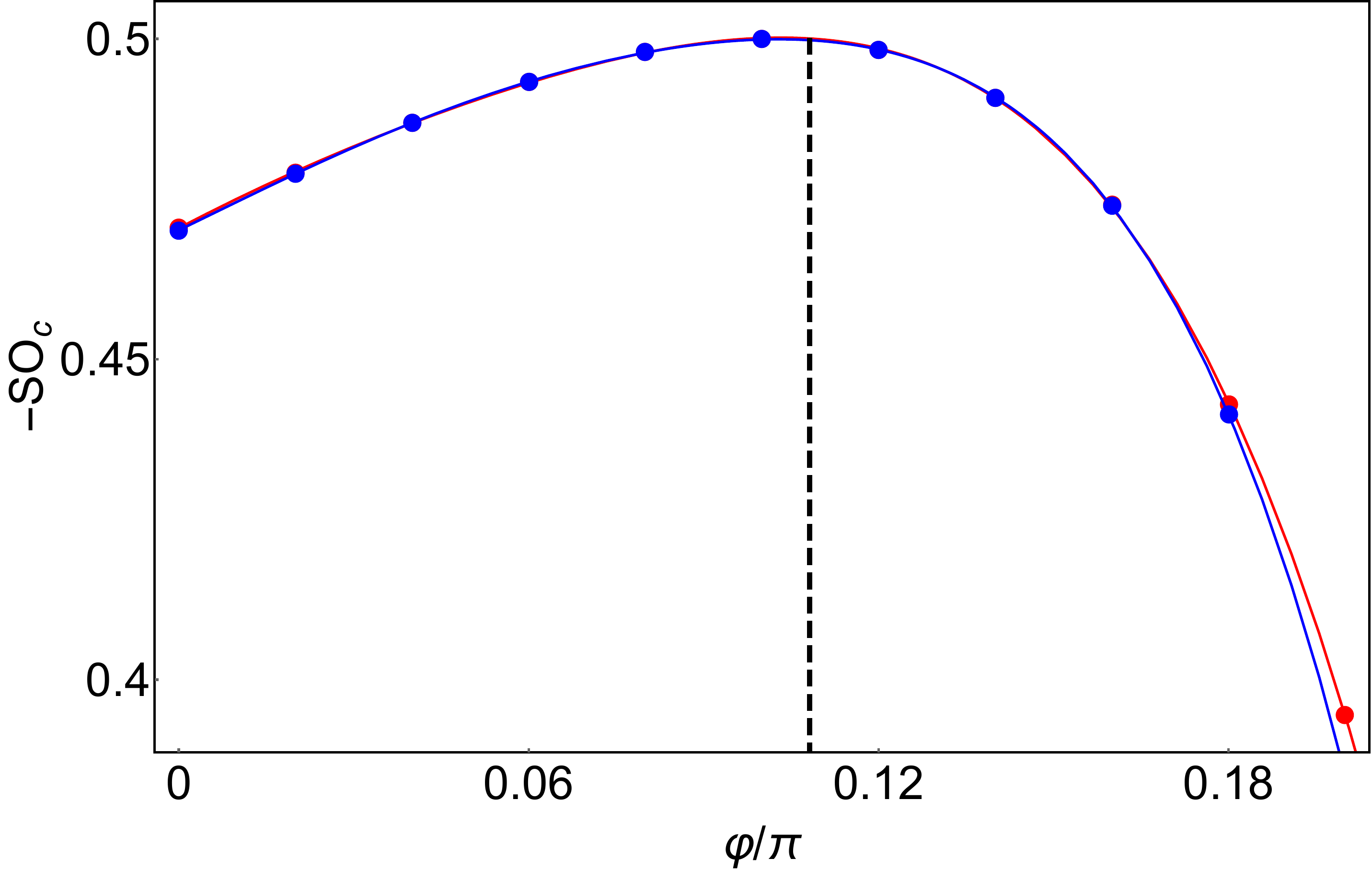}
	\end{center}
	\caption{String order parameter ${\rm SO}_c$ for the infinite
bilinear biquadratic spin-$1$ model [see Eq. (\ref{bili})] as a function of
$\varphi$. The ground MPSs are obtained by virtue of the iTEBD algorithm
with bond dimensions $D=16$ (red line) and $24$ (blue line).
The maximal value ${\rm SO}_c=\frac 12$ is attained at the ALKT point
($\varphi/\pi\approx 0.108$).
}
	\label{fig2}
\end{figure}

This full model is invariant under TR transformation,
and the non-zero
${\rm SO}_c$ that characterizes the ground-state SPT phase can be
unambiguously confirmed via numerical calculations.
Specifically, we perform our simulations using the infinite
time-evolving block decimation (iTEBD) method to obtain the canonical
representation of the ground-state
MPS. Our calculated SOP, plotted as a function of
$\varphi/\pi$ in Fig. \ref{fig2} for bond dimensions $D=16$ and $24$,
reaches its maximum value ${\rm SO_c=-\frac 12}$ at the point $\sin\varphi=1/3$
($\varphi/\pi\approx 0.1082$), which corresponds to the AKLT model.

\section{Conclusion}
\label[section]{conclusion}

In this work, we have developed a general framework for partial TR
transformations on the SPT phase of $1$D quantum lattice systems,
and established rigorous physical criteria for defining and quantifying
such partial anti-unitary operations. We distilled three consistency criteria
for legitimate partial TR operations, and demonstrated that
full compliance with all criteria is achieved once the MPS is cast into
its canonical form and the partial TR transformation is applied to a block
of sufficiently large contiguous sites. Building upon this construction, we propose
SOPs to diagnose the classification of TR-SPT phases,
either in canonical or non-canonical MPS form,
and the validity has been demonstrated by applying it to concrete
physical systems, including an MPS ansatz and a bilinear-biquadratic Heisenberg
model with TR symmetry.

There are many issues that require further investigation.
A key challenging task lies in extending partial TR transformations to $2$D
tensor-network frameworks, which involves establishing the canonical form
of the states and elucidating the interplay between TR symmetry,
intrinsic topological order, and SET phases.
Second, since the proposed ${\rm SO}_c$ for canonical MPSs corresponds to a physically
measurable quantity, its experimental
realization--for instance, in quantum simulators or cold-atom platforms--merits
careful assessment. Finally, the intricate relationship between partial TR
transformations and the gauging of anti-unitary symmetries warrants deeper
investigation, as it may elucidate symmetry anomalies, boundary spin
fractionalization, and the global topological structure reflected in nonlocal
correlators of quantum many-body systems.

\acknowledgments {This work was supported by the National Natural
Science Foundation of China (Grant No. 12471443).}

\appendix

\section{Proofs of properties for the canonical MPS}
\label{appda}

We first prove that the similarity transformation $X_A\equiv X$
given in Eq. (\ref{relation}) for a canonical MPS possessing TR
symmetry is unitary, i.e., $X^{-1}=X^\dagger$.
Let us denote the TR transformed MPS tensor as
$\tilde{A}^i=\sum_{ii^\prime}U_y^{ii^\prime}(A^{i^\prime})^*$.
By construction, $\tilde{A}^i$ automatically satisfies the canonical
MPS normalization condition:
\begin{equation}
\sum_i\tilde{A}^i(\tilde{A}^i)^\dagger =\sum_i(A^i)^*(A^i)^T=I.
\label{appcano}
\end{equation}
On the other hand, $\tilde{A}^i$ is related to the original $A^i$ via
$\tilde{A}^i=X A^iX^{-1}$. Substituting this relation into the
left-hand side of Eq. (\ref{appcano}) gives
\begin{equation}
\sum_i\tilde{A}^i(\tilde{A}^i)^\dagger
=\sum_i XA^i(X^\dagger X)^{-1}(A^i)^\dagger X^\dagger.
\end{equation}
Equating the above two expressions yields
\begin{equation}
\sum_iA^i(X^\dagger X)^{-1}(A^i)^\dagger =(X^\dagger X)^{-1},
\end{equation}
which identifies $(X^\dagger X)^{-1}$ as a right eigenvector of the transfer matrix
$E_A$ with eigenvalue $\eta_1=1$. Since the dominant (unit eigenvalue) right
eigenvector $|\Phi_R\rangle$ of $E_A$ is unique, we conclude
$(X^\dagger X)_{ij}=\langle ij|\Phi_R\rangle =\delta_{ij}$, proving $X$ is unitary.

We next prove that the singular-value matrix $\Lambda$
appearing in the canonical MPS representation $\{A^i=\Gamma^i\Lambda\}$
and $\{\bar{A}^i=\Lambda\Gamma^i\}$ commutes with the transformation $X$.
Note that this fact has ever been used in Ref. \cite{pollmann2010};
below we supplement the rigorous proof of it.
From the definition of $\tilde{A}^i$ and the unitarity of $X$,
we rewrite the transformed tensor as
$\tilde{A}^i=XA^iX^\dagger=X\Gamma^i\Lambda X^{\dagger}$
which is itself a canonical MPS tensor with the same singular-value matrix $\Lambda$.
This means we can write $\tilde{A}^i\equiv\tilde{\Gamma}^i\Lambda$,
where $\tilde{\Gamma}^i=X\Gamma^i\Lambda X^{\dagger}\Lambda^{-1}$. Since
the set $\{\Lambda\tilde{\Gamma}^i\}$ must satisfy the left-canonical
normalization condition
\begin{equation}
\sum_i(\Lambda\tilde{\Gamma}^i)^\dagger \Lambda\tilde{\Gamma}^i
=\sum_i(\tilde{\Gamma}^i)^\dagger \Lambda^2\tilde{\Gamma}^i=I,
\end{equation}
substituting the explicit form of $\tilde{\Gamma}^i$ into this condition yields
\begin{equation}
(\Lambda^{-1} X\Lambda) \sum_i(\Gamma^i)^\dagger X^\dagger \Lambda^2 X\Gamma^i
(\Lambda X^{\dagger}\Lambda^{-1})=I.
\end{equation}
Rearranging this identity gives
\begin{equation}
\sum_i \bar{A}^\dagger (\Lambda^{-1}X^\dagger\Lambda^2X\Lambda^{-1})\bar{A}
=\Lambda^{-1}X^\dagger\Lambda^2X\Lambda^{-1},
\end{equation}
where $\bar{A}^i\equiv \Lambda\Gamma^i$ denotes the left-canonical conjugate
MPS tensor. The term
$\Lambda^{-1}X^\dagger\Lambda^2X\Lambda^{-1}=I$ is identified as the unique
dominant left eigenvector $\langle ij|\bar{\Phi}_L\rangle =\delta_{ij}$ of the transfer matrix
$E_{\bar{A}}$, corresponding to the eigenvalue $\eta_1=1$. This enforces
$X^\dagger\Lambda^2 X=\Lambda^2$, which directly gives the relation
$[X,\Lambda]=0$.

\section{Derivation of the string order parameter formula for the general MPS}
\label{appdb}

Let us begin with the equality presented in Eq. (\ref{stringT1}),
which specifies the SOP for a general non-canonical MPS as
\begin{equation}
	{\rm SO}=\langle\Psi_L|I\otimes (X_A^{-1})^T
	(|\Psi_R\rangle\langle\Psi_L|)^{T_2}I\otimes X_A^T|\Psi_R\rangle .
\end{equation}
To expand this expression, we insert four copies of the identity
$I\otimes I=\sum_{k_1k_2}|k_1k_2\rangle\langle k_1k_2|$
between the operators and state vectors, and then obtain
\begin{eqnarray}
	{\rm SO}&=&\sum_{k_1,\cdots,k_8}\langle\Psi_L|k_1k_2\rangle\langle k_1k_2|
I\otimes (X_A^{-1})^T|k_3k_4\rangle  \nonumber \\
&&\times\langle k_3k_4|(|\Psi_R\rangle\langle\Psi_L|)^{T_2}|k_5k_6\rangle \nonumber \\
&&\times\langle k_5k_6|I\otimes X_A^T|k_7k_8\rangle\langle k_7k_8|\Psi_R\rangle \nonumber \\
&=&{\rm Tr}[\zeta^*(X_A^T)^{-1}\zeta^\dagger\xi X_A \xi^T],
\label{proof1}
\end{eqnarray}
where the trace operation naturally emerges from summing over all indices $k_i$,
and we have invoked the following identity for the partial transpose
\begin{eqnarray}
\langle k_3k_4|(|\Psi_R\rangle\langle\Psi_L|)^{T_2}|k_5k_6\rangle &=&\langle k_3k_6|\Psi_R\rangle\langle\Psi_L|k_5k_4\rangle \nonumber \\
&=&\xi_{k_3k_6}\zeta^*_{k_5k_4}.
\end{eqnarray}
Making use of $\xi^T\zeta^*=X_A^{-1}\xi^\dagger\zeta X_A$
[cf. Eq. (\ref{rela})], one
consequently obtains
\begin{eqnarray}
{\rm SO}&=&{\rm Tr}[(X_A^T)^{-1}\zeta^\dagger\xi X_A(X_A^{-1}\xi^\dagger\zeta X_A)]
\nonumber \\
&=&{\rm Tr}[X_A(X_A^{-1})^T\zeta^\dagger\xi\xi^\dagger\zeta] \nonumber \\
&=&\pm{\rm Tr}[(X_AX_A^\dagger)\zeta^\dagger\xi\xi^\dagger\zeta],
\end{eqnarray}
in which we have used the fact $X_A^{-1}=e^{i\phi}X_A^*$ to derive the equality in the third line.


\begin{thebibliography}{99}





\bibitem{kane1} C.L. Kane, E.J. Mele, Quantum Spin Hall Effect in Graphene,
Phys. Rev. Lett. 95, 226801 (2005). DOI: https://doi.org/10.1103/PhysRevLett.95.226801



\bibitem{kane2} L. Fu, C.L. Kane, E. Mele, Topological Insulators in Three Dimensions,
Phys. Rev. Lett. 98, 106803 (2007). DOI: https://doi.org/10.1103/physrevlett.98.106803

\bibitem{moore} J.E. Moore and L. Balents, Topological invariants of
time-reversal-invariant band structures, Physical review. B,
2007, 75, 121306 (R) (2007). DOI: https://doi.org/10.1103/PhysRevB.75.121306


\bibitem{kane3} L. Fu and C.L. Kane, Superconducting Proximity Effect
and Majorana Fermions at the Surface of a Topological Insulator,
Phys. Rev. Lett. 100, 096407 (2008). DOI: https://doi.org/10.1103/PhysRevLett.100.096407

\bibitem{kaneRMP} M.Z. Hasan and C.L. Kane, Colloquium: Topological insulators,
Rev. Mod. Phys. 82, 3045 (2010). DOI: https://doi.org/10.1103/RevModPhys.82.3045

\bibitem{zhangRMP} X.-L. Qi and S.-C. Zhang, Topological insulators and superconductors,
Rev. Mod. Phys. 83, 1057 (2011). DOI: https://doi.org/10.1103/RevModPhys.83.1057


\bibitem{wong2012} C.L.M. Wong and K.T. Law,
Majorana Kramers doublets in $d_{x^2-y^2}$-wave superconductors with Rashba spin-orbit coupling,
Phys. Rev. B 86, 184516 (2012).
DOI: https://doi.org/10.1103/PhysRevB.86.184516


\bibitem{wen2009} Z.-C. Gu and X.-G. Wen, Tensor-entanglement-filtering
renormalization approach and symmetry-protected topological order,
Phys. Rev. B 80,155131 2009. DOI: https://doi.org/10.1103/PhysRevB.80.155131

\bibitem{pollmann2010} F. Pollmann, A.M. Turner, E. Berg, M. Oshikawa,
Entanglement spectrum of a topological phase in one dimension, Phys. Rev. B 81, 064439 (2010).
DOI: https://doi.org/10.1103/PhysRevB.81.064439

\bibitem{wen1} X. Chen, Z.-C. Gu and X.-G. Wen, Classification of gapped
symmetric phases in one-dimensional spin systems, Phys. Rev. B 83,035107 (2011).
DOI: https://doi.org/10.1103/PhysRevB.83.035107


\bibitem{schuch2011} N. Schuch, D. P\'{e}rez-Garc\'{\i}a, and I. Cirac,
Classifying quantum phases using matrix product states and projected entangled pair
states, Phys. Rev. B 84, 165139 (2011). DOI: https://doi.org/10.1103/PhysRevB.84.165139

\bibitem{wen2} X. Chen, Z.-C. Gu and X.-G. Wen,
Complete classification of one-dimensional gapped quantum phases in interacting spin systems,
Phys. Rev. B 84,235128 (2011).
DOI: https://doi.org/10.1103/PhysRevB.84.235128


\bibitem{pollmann2012s} F. Pollmann, E. Berg, A.M. Turner, and M. Oshikawa,
Symmetry protection of topological phases in one-dimensional
quantum spin systems, Phys. Rev. B 85, 075125 (2012).
DOI: https://doi.org/10.1103/PhysRevB.85.075125


 \bibitem{ogata2019} Y. Ogata A $\mathbb{Z}_2$-index of symmetry protected topological phases
 with time reversal symmetry for quantum spin chains, Commun. Math. Phys. 374, 705 (2020).


\bibitem{haldane} Haldane, Contiuum dynamics of the 1-D Heisenberg antiferromagnet:
identification with the O(3) nonlinear sigma model, Phys. Lett. A 93, 464 (1983);
DOI: https://doi.org/10.1016/0375-9601(83)90631-X

\bibitem{AKLT} I. Affleck, T. Kennedy, E.H. Lieb and H. Tasaki,
Rigorous results on valence-bond ground states in antiferromagnets,
Phys. Rev. Lett. 59, 799 (1987). DOI: https://doi.org/10.1103/PhysRevLett.59.799


\bibitem{anomaly1} X.-G. Wen,
Emergent anomalous higher symmetries from topological order and from dynamical
electromagnetic field in condensed matter systems, Phys. Rev. B 99, 205139 (2019).
DOI: https://doi.org/10.1103/PhysRevB.99.205139


\bibitem{anomaly2} S.C. Furuya and Y. Horinouchi, Translation constraints
on quantum phases with twisted boundary conditions, Phys. Rev. B 100, 174435 (2019).
DOI: https://doi.org/10.1103/PhysRevB.100.174435


\bibitem{chen2011} X. Chen, Z.-X. Liu, X.-G. Wen,
Two-dimensional symmetry-protected topological orders and their protected
gapless edge excitations, Phys. Rev. B 84, 235141 (2011).
DOI: https://doi.org/10.1103/PhysRevB.84.235141


\bibitem{SET1} M. Levin and A. Stern, Classification and analysis of
two-dimensional Abelian fractional topological insulators, Phys. Rev. B 86, 115131 (2012).
DOI: https://doi.org/10.1103/PhysRevB.86.115131


\bibitem{SET2} A.M. Essin and M. Hermele, Classifying fractionalization:
Symmetry classification of gapped $\mathbb{Z}_2$ spin liquids in two dimensions,
Phys. Rev. B 87, 104406 (2013).
DOI: https://doi.org/10.1103/PhysRevB.87.104406


\bibitem{SET3} A. Mesaros and Y. Ran, Classification of symmetry enriched
topological phases with exactly solvable models, Phys. Rev. B 87,155115 (2013).
DOI: https://doi.org/10.1103/PhysRevB.87.155115

\bibitem{SET4} Y.-M. Lu and A. Vishwanath, Classification and properties of
symmetry-enriched topological phases: Chern-simons approach with applications
to $\mathbb{Z}_2$ spin liquids, Phys. Rev. B 93, 155121 (2016).
    DOI: https://doi.org/10.1103/PhysRevB.93.155121



\bibitem{SET6} L. Haller, W.-T. Xu, Y.-J. Liu and F. Pollmann,
Quantum phase transition between symmetry enriched topological phases
in tensor-network states,
Phys. Rev. Research 5, 043078 (2023).
DOI: https://doi.org/10.1103/PhysRevResearch.5.043078


\bibitem{SET5} D.J. Williamson, N. Bultinck and F. Verstraete, Symmetry-enriched
topological order in tensor networks: Defects, gauging and anyon condensation,
Quantum 10, 2199 (2026).
Doi: https://doi.org/10.22331/q-2026-09-01-2199



\bibitem{den} M. den Nijs and K. Rommelse, Preroughening transitions in crystal
surfaces and valence-bond phases in quantum spin chains, Phys. Rev. B 40, 4709 (1989).
DOI: https://doi.org/10.1103/PhysRevB.40.4709

\bibitem{cirac2012} J. Haegeman, D. P\'{e}rez-Garc\'{\i}a, I. Cirac and N. Schuch,
Order Parameter for Symmetry-Protected Phases in One Dimension,
Phys. Rev. Lett. 109, 050402 (2012).
DOI: https://doi.org/10.1103/PhysRevLett.109.050402

\bibitem{pollmann2012} F. Pollmann, A.M. Turner, Detection of symmetry-protected
topological phases in one dimension, Phys. Rev. B 86,125441 (2012).
DOI: https://doi.org/10.1103/PhysRevB.86.125441

\bibitem{pollmann2013} C.Y. Huang, X. Chen and  F. Pollmann,
Detection of Symmetry Enriched Topological Phases,
Phys. Rev. B 90, 045142 (2014).
DOI: https://doi.org/10.1103/PhysRevB.90.0451


\bibitem{TFT2025} S.D. Pace, \"{O}.M. Aksoy, H.T. Lam, Spacetime symmetry-enriched
SymTFT: from LSM anomalies to modulated symmetries and beyond,
SciPost Phys. 20, 007 (2026).
DOI: https://doi.org/10.21468/SciPostPhys.20.1.007


\bibitem{chenPRX} X. Chen and A. Vishwanath, Towards Gauging Time-Reversal Symmetry:
A Tensor Network Approach,
Phys. Rev. X 5, 041034 (2015). DOI: https://doi.org/10.1103/PhysRevX.5.041034




\bibitem{jones2026} L.E. Bottini, Nick G. Jones, Reflections on time-reversal in
the symmetry topological field theory, SciPost Phys. Core 9, 050 (2026).
DOI: https://doi.org/10.21468/SciPostPhysCore.9.3.050



\bibitem{cen} L.-X. Cen, Spatial reflection and associated string order in quantum
spin chains, Phys. Rev. B 80, 132405 (2009).
DOI: https://doi.org/10.1103/PhysRevB.80.132405


\bibitem{BLBQ1} A. L\"{a}uchli, G. Schmid, and S. Trebst, Spin nematics correlations
in bilinear-biquadratic $S=1$ spin chains, Phys. Rev. B 74, 144426 (2006).
DOI: https://doi.org/10.1103/PhysRevB.74.144426

\bibitem{BLBQ2} D. Jakab, G. Szirmai and Z. Zimbor\'{a}s,
The bilinear-biquadratic model on the complete graph,
J. Phys. A: Math. Theor. 51 105201 (2018).
DOI: https://doi.org/10.1088/1751-8121/aaa92b


\end{thebibliography}
\end{document}